\documentclass[11pt]{article}

\usepackage[a4paper,margin=2.7cm]{geometry}
\usepackage{amsmath,amssymb,amsthm,mathtools}
\usepackage{accents}
\usepackage{enumitem}
\usepackage{nicematrix}
\usepackage{microtype}
\usepackage{hyperref}

\hypersetup{colorlinks=true,linkcolor=black,citecolor=black,urlcolor=black}
\setlist[itemize]{itemsep=0pt,parsep=0pt,label={$\vcenter{\hbox{\scriptsize$\bullet$}}$}}

\newcommand{\R}{\mathbb{R}}
\newcommand{\Q}{\mathbb{Q}}
\newcommand{\Z}{\mathbb{Z}}
\newcommand{\F}{\mathbb{F}}
\newcommand{\supp}{\operatorname{supp}}
\newcommand{\eqdet}{\operatorname{eqdet}}
\newcommand{\diag}{\operatorname{diag}}
\newcommand{\cone}{\operatorname{cone}}
\newcommand{\cH}{\mathcal{H}}
\newcommand{\sq}[1]{\accentset{\vbox{\hrule height 0.4pt\hbox{\vrule width 0.4pt height 1.6pt\hspace{0.45em}\vrule width 0.4pt height 1.6pt}}}{#1}}

\newtheorem{theorem}{Theorem}[section]
\newtheorem{lemma}[theorem]{Lemma}
\newtheorem{proposition}[theorem]{Proposition}
\newtheorem{corollary}[theorem]{Corollary}
\theoremstyle{remark}

\newtheorem{example}[theorem]{Example}

\title{Totally equimodular matrices: polarity and recognition}
\author{Roland Grappe\thanks{LAMSADE (CNRS UMR7243), Universit\'e Paris Dauphine-PSL, Paris, France.
 E-mail: \href{mailto:roland.grappe@lamsade.dauphine.fr}{roland.grappe@lamsade.dauphine.fr}. ORCID: 0000-0002-7093-2175.}
\and Mathieu Vall\'ee\thanks{Max Planck Institute for Mathematics in the Sciences, Leipzig, Germany.
 E-mail: \href{mailto:vallee@mis.mpg.de}{vallee@mis.mpg.de}. ORCID: 0000-0001-6336-9225.}}
\date{}

\begin{document}
\maketitle

\begin{abstract}
A matrix is totally equimodular if, for each of its row-induced submatrices of full row rank, all nonzero maximal minors have the same absolute value. Totally equimodular matrices generalize totally unimodular matrices and naturally arise in the study of box-totally dual integral systems. Chervet, Grappe, and Vall\'ee showed that the rows of totally equimodular $0,\pm1$ matrices of full row rank decompose into four types of building blocks. We show that the polar of such a square matrix has the same decomposition up to exchanging the roles of two types of blocks. Building on this, we give a polynomial-time algorithm deciding whether a rational matrix of full row rank is totally equimodular. As an application, one can decide in polynomial time whether a simplicial cone is box-integer and, in the full-dimensional case, compute its Schrijver system.

\medskip\noindent\textbf{Keywords:} Totally equimodular matrices $\cdot$ Totally unimodular matrices $\cdot$ Box-total dual integrality $\cdot$ Box-integer cones $\cdot$ Recognition algorithm

\noindent\textbf{Mathematics Subject Classification (2020):} 90C27 $\cdot$ 90C57 $\cdot$ 15B36
\end{abstract}

\section{Introduction}

A full row rank matrix $A\in\Q^{m\times n}$ is \emph{equimodular} if all its nonzero $m\times m$ subdeterminants have the same absolute value, denoted by $\eqdet(A)$. A matrix is \emph{totally equimodular} if every row-induced submatrix of full row rank is equimodular. Totally equimodular matrices generalize totally unimodular matrices and naturally appear in the study of box-totally dual integral (box-TDI) systems and polyhedra~\cite{CGR,LP}.

Chervet, Grappe, and Vall\'ee~\cite{CGV} studied the sets of row vectors of totally equimodular $0,\pm1$ matrices of full row rank, called \emph{te-sets}. They introduced four types of building blocks, the \emph{te-bricks}: tu-sets, te-laces, thin te-interlaces, and thick te-interlaces. They proved that a linearly independent set of $0,\pm1$ vectors is a te-set if and only if it is the disjoint union of te-bricks satisfying a compatibility condition called \emph{mutual total unimodularity}. The precise definitions are recalled in Section~\ref{sec:tesets}. They observed that a candidate decomposition into te-bricks can be computed in polynomial time, but left open whether the mutual total unimodularity of the resulting bricks can be decided in polynomial time. We give an algorithm that settles this question and answers the full row rank case of~\cite[Open~Problem~1]{CGR}.

\begin{theorem}\label{thm:main}
One can decide in polynomial time whether a rational matrix of full row rank is totally equimodular.
\end{theorem}

The general case remains open, and no decomposition theorem is known for general totally equimodular matrices, a question raised in~\cite[Section~3.2]{CGV}.
\medskip

Our main tool, given in Section~\ref{sec:inverse}, describes the polar $A^\star$ of a spanning te-set $A$, that is, the rescaling of $-A^{-\mathsf T}$, which is a te-set by~\cite[Theorem~3.6]{CGV}. We show in Theorem~\ref{thm:dual} that its decomposition is obtained from that of $A$ by exchanging the roles of te-laces and thin te-interlaces. This extends~\cite[Corollary~3.38]{CGV} from spanning te-interlaces to arbitrary spanning te-sets. Non-spanning te-sets reduce to spanning ones by adding rows of the identity matrix, which are added to the tu-set of the decomposition.

In Section~\ref{sec:recognition}, we compute a candidate decomposition from the binary matroid of the rows, and we explain how to recognize each te-brick. It remains to decide mutual total unimodularity, which involves exponentially many row subsets. 
The main ingredient is Proposition~\ref{prop:recognition} which describes a two layered usage of Camion's theorem on the uniqueness of totally unimodular signings together with the decomposition of the polar.

In Section~\ref{sec:applications}, we deduce that one can decide in polynomial time whether a simplicial cone, or the polar of a simplicial cone, is box-integer, which answers a question of~\cite{CGR} for these cones. In the full-dimensional case, we also compute the Schrijver system of a full-dimensional box-integer simplicial cone, and show that its size is at most quadratic, which is best possible.

\section{Decomposition of the polar}\label{sec:inverse}

\subsection{Decomposition of te-sets}\label{sec:tesets}

Throughout, matrices have rational entries, and the rows of a matrix with $m$ rows are indexed by $[m]=\{1,\ldots,m\}$. For a matrix $A$, a set $I$ of row indices, and a set $J$ of column indices, we write $A_I$, $A^J$, and $A_I^J$ for the submatrices induced by the rows in $I$, by the columns in $J$, and by both, respectively. We identify a matrix with its set of rows.
A linearly independent set of vectors of $\R^n$ is \emph{spanning} if it spans $\R^n$, that is, if its matrix is square.
The \emph{support} $\supp(x)$ of a vector $x$ is the set of indices of its nonzero coordinates. \emph{Rescaling} a matrix means replacing each nonzero row by its positive multiple which is a primitive integer vector. Multiplying rows by nonzero scalars preserves total equimodularity. Note that rescaling a totally equimodular matrix yields a $0,\pm1$ matrix, since each of its rows is equimodular. \emph{Resigning} a matrix means multiplying some of its rows and columns by $-1$, which preserves both total unimodularity and total equimodularity.
\medskip

Following~\cite{CGV}, in which small examples can be found, a linearly independent set of $0,\pm1$ vectors is called a:
\begin{itemize}
\item \emph{te-set} if its associated matrix is totally equimodular,
\item \emph{tu-set} if its associated matrix is totally unimodular,
\item \emph{te-lace} if it is a te-set, not a tu-set, and all its proper subsets are tu-sets,
\item \emph{te-interlace} if it is a te-set, not a tu-set, and each pair of vectors is a te-lace.
\end{itemize}
By~\cite[Lemma~3.15]{CGV}, two linearly independent $0,\pm1$ vectors form a te-lace if and only if they have the same support. Hence, two vectors of a te-set form a tu-set if and only if their supports differ, and a set of at least two $0,\pm1$ vectors is a te-interlace if and only if it is a te-set whose vectors have the same support. By~\cite[Lemma~3.9 and Remark~3.36]{CGV}, a te-interlace $X$ is either \emph{thin}, that is, $\eqdet(X)=2^{|X|-1}$, or \emph{thick}, that is, $\eqdet(X)=2^{|X|}$, and in both cases
\begin{equation}\label{eq:subsets}
 \eqdet(Y)=2^{|Y|-1}\quad\text{for every nonempty }Y\subsetneq X.
\end{equation}
A \emph{te-brick} is a tu-set, a te-lace, or a te-interlace. Since a te-lace of size two is also a thin te-interlace, we use the convention that te-laces have size at least three, te-laces of size two being considered as thin te-interlaces.
\medskip

Let $A$ be a linearly independent set of $m$ vectors of $\{0,\pm1\}^n$, and let $[m]=U\sqcup L_1\sqcup\cdots\sqcup L_k\sqcup S_1\sqcup\cdots\sqcup S_s\sqcup T_1\sqcup\cdots\sqcup T_t$ be a partition of its row indices such that
\begin{equation}\label{eq:decomp}
 A=\underbrace{A_{U_{}}}_{\text{tu-set}}
 \sqcup\underbrace{A_{L_1}\sqcup\cdots\sqcup A_{L_k}}_{\text{te-laces}}
 \sqcup\underbrace{A_{S_1}\sqcup\cdots\sqcup A_{S_s}}_{\text{thin te-interlaces}}
 \sqcup\underbrace{A_{T_1}\sqcup\cdots\sqcup A_{T_t}}_{\text{thick te-interlaces}}.
\end{equation}
A set $I\subseteq[m]$ is \emph{admissible} if it contains no $L_i$ and at most one element of every $S_j$ and every $T_j$. The te-bricks of~\eqref{eq:decomp} are \emph{mutually totally unimodular}, or \emph{mutually-tu}, if $A_I$ is a tu-set for every admissible set $I$.

\begin{theorem}[{\cite[Theorem~3.8]{CGV}}]\label{thm:decomposition}
A linearly independent set of $0,\pm1$ vectors is a te-set if and only if it is a disjoint union of mutually-tu te-bricks, as in~\eqref{eq:decomp}.
\end{theorem}

If the te-bricks of~\eqref{eq:decomp} are mutually-tu, we call~\eqref{eq:decomp} the \emph{decomposition} of $A$, which is unique by~\cite{CGV} with our convention on te-laces of size two. It determines the equideterminant as follows.

\begin{proposition}[{\cite[Corollary~3.11]{CGV}}]\label{prop:eqdet}
If $A$ is a te-set with decomposition~\eqref{eq:decomp}, then
\vspace*{-.25cm}
\[
 \eqdet(A)=2^{k}\prod_{j=1}^{s}\eqdet(A_{S_j})\prod_{j=1}^{t}\eqdet(A_{T_j})=2^{k+\sum_{j=1}^{s}(|S_j|-1)+\sum_{j=1}^{t}|T_j|}.
\]
\end{proposition}

A special case is the following.

\begin{lemma}[{\cite[Lemma~3.1]{CGV}}]\label{lem:eqdet-one}
A full row rank $0,\pm1$ totally equimodular matrix of equideterminant one is totally unimodular.
\end{lemma}

Conversely, a totally unimodular matrix of full row rank has equideterminant one.
Hence, a te-set is a tu-set if and only if its equideterminant is one. Subsets of te-sets inherit their decomposition as follows.

\begin{lemma}\label{lem:subset}
If $A$ is a te-set with decomposition~\eqref{eq:decomp} and $I\subseteq[m]$, then the decomposition of $A_I$ consists of the te-laces $A_{L_i}$ with $L_i\subseteq I$, the te-interlaces $A_{S_j\cap I}$ and $A_{T_j\cap I}$ with at least two elements, thin except the $A_{T_j}$ with $T_j\subseteq I$, and a tu-set formed by the remaining rows.
\end{lemma}

\begin{proof}
Each such $A_{S_j\cap I}$ or $A_{T_j\cap I}$ is a te-set whose vectors have the same support, hence a te-interlace, which is thin by~\eqref{eq:subsets} unless it is some $A_{T_j}$. The set of remaining rows and the row subsets admissible with respect to this partition of $A_I$ are of the form $A_J$ with $J$ admissible, hence are tu-sets. We conclude by uniqueness of the decomposition.
\end{proof}

\subsection{Square completion and polar}\label{sec:star}

To deal with non-square totally equimodular matrices of full row rank, we complete them into square matrices. Let $A$ be a linearly independent set of $m$ vectors of $\{0,\pm1\}^n$, and let $J$ be a set of $m$ columns such that $A^J$ is nonsingular. The \emph{square completion} of $A$ with respect to $J$ is the $0,\pm1$ matrix $\sq A$ obtained by adding to $A$ the unit vectors $e_j$ for $j\in J^c = [m]\setminus J$. Its rows are indexed by $[n]$, so that $\sq A_{[m]}=A$, and we denote by $K=[n]\setminus[m]$ the set of its added rows. Hence, up to permuting columns, $\sq A$ is the following matrix, which is invertible since $A^J$ is:
\[
 \sq A=\;
 \begin{bNiceArray}{cc}[first-row,first-col,code-for-first-row=\scriptstyle,code-for-first-col=\scriptstyle]
 & J & J^c\\
 [m] & A^J & A^{J^c}\\
 K & 0 & \mathbf{I}
 \end{bNiceArray}\!.
\]

\begin{lemma}\label{lem:completion}
The set $A$ is a te-set if and only if $\sq A$ is a te-set. Moreover, if $A$ is a te-set with decomposition~\eqref{eq:decomp}, then the decomposition of $\sq A$ is obtained from~\eqref{eq:decomp} by replacing $U$ by $U\sqcup K$.
\end{lemma}

\begin{proof}
Identify each added row with the column of its nonzero entry, and let $I\subseteq[m]$ and $K'\subseteq K$. Expanding a maximal minor of $\sq A_{I\cup K'}$ along its rows in $K'$ shows that it is, up to sign, a maximal minor of $A_I$. Hence $\sq A_{I\cup K'}$ is equimodular, respectively a tu-set, whenever $A_I$ is. Since $A=\sq A_{[m]}$ and $\sq A$ is invertible, the first statement follows. For the second one, $\sq A_{U\sqcup K}$ is a tu-set, and every admissible subset of $[n]$ is of the form $I\cup K'$ with $I\subseteq[m]$ admissible.
\end{proof}

For an invertible matrix $M$, we write $M^{-\mathsf T}=(M^{-1})^{\mathsf T}$, and we index the rows and columns of $M^{-\mathsf T}$ as those of $M$.

\begin{theorem}[{\cite[Theorem~3.6]{CGV}}]\label{thm:inverse-transpose}
An invertible matrix $M$ is totally equimodular if and only if $M^{-\mathsf T}$ is totally equimodular.
\end{theorem}

For a set $I$ of row indices and a set $J$ of column indices of $M$ with $|I|=|J|$, Jacobi's complementary minor identity states that $|\det((M^{-\mathsf T})^J_I)|=|\det(M^{J^c}_{I^c})|/|\det M|$, where complements $I^c$ and $J^c$ are taken in the sets of row and column indices of $M$. Hence $(M^{-\mathsf T})_I$ is equimodular if and only if $M_{I^c}$ is, and then $\eqdet((M^{-\mathsf T})_I)=\eqdet(M_{I^c})/|\det M|$, with the convention that the empty matrix has equideterminant one.

\medskip

The \emph{polar} of an invertible matrix $M$ is the matrix $M^\star$ obtained by rescaling $-M^{-\mathsf T}$, and we write $M^\star_I=(M^\star)_I$ for a set $I$ of row indices. The rows of $M^\star$ generate the polar of the cone generated by the rows of $M$, explaining its name, see Section~\ref{sec:applications}. By Theorem~\ref{thm:inverse-transpose}, $M$ is totally equimodular if and only if $M^\star$ is. If $M$ is totally equimodular, then every row of $M^{-\mathsf T}$ is equimodular, so $M^\star$ is a $0,\pm1$ matrix and $M^\star=-\diag(\rho)M^{-\mathsf T}$ with $\rho_a=|\det M|/\eqdet(M_{\{a\}^c})$ for every row index $a$.
Whence, for every set $I$ of row indices we have
\begin{equation}\label{eq:star}
 \eqdet(M^\star_I)=\prod_{a\in I}\rho_a\cdot\frac{\eqdet(M_{I^c})}{|\det M|}.
\end{equation}

By Lemma~\ref{lem:completion} and Theorem~\ref{thm:inverse-transpose}, a linearly independent set $A$ of $0,\pm1$ vectors is a te-set if and only if $\sq A^\star$ is totally equimodular, that is, if and only if $\sq A^\star$ is a te-set, since $\sq A^\star$ is invertible and rescaled.

\begin{lemma}\label{lem:involution}
If $A$ is an invertible $0,\pm1$ matrix, then $(A^\star)^\star=A$.
\end{lemma}

\begin{proof}
We have $A^\star=-\diag(\lambda)A^{-\mathsf T}$ for a positive vector $\lambda$, so $-(A^\star)^{-\mathsf T}=\diag(\lambda)^{-1}A$, whose rescaling is $A$.
\end{proof}

\subsection{Decomposition of the polar of te-sets}\label{sec:dual}

For a spanning te-set $A$, the decomposition of $A^\star$ is obtained from that of $A$ by exchanging the index sets of te-laces and thin te-interlaces.

\begin{theorem}\label{thm:dual}
If $A$ is a spanning te-set with decomposition~\eqref{eq:decomp}, then $A^\star$ has decomposition
\[
 A^\star=\underbrace{A^\star_{U_{}}}_{\text{tu-set}}
 \sqcup\underbrace{A^\star_{L_1}\sqcup\cdots\sqcup A^\star_{L_k}}_{\text{thin te-interlaces}}
 \sqcup\underbrace{A^\star_{S_1}\sqcup\cdots\sqcup A^\star_{S_s}}_{\text{te-laces}}
 \sqcup\underbrace{A^\star_{T_1}\sqcup\cdots\sqcup A^\star_{T_t}}_{\text{thick te-interlaces}},
\]
where $A^\star_{S_j}$ is a thin te-interlace if $|S_j|=2$.
\end{theorem}

\begin{proof}
Let ${\cal{P}} = \{U,L_1,\ldots,L_k,S_1,\ldots,S_s,T_1,\ldots,T_t\}$ be the partition corresponding to the decomposition of $A$ as in~\eqref{eq:decomp}.
For $X\in\cal P$, let $\rho_X$ be $1$, $2$, $2$, or $4$, according to whether $A_X$ is a tu-set, a te-lace, a thin te-interlace, or a thick te-interlace. We first show that, for every $I\subseteq[m]$,
\begin{equation}\label{eq:product}
 \eqdet(A^\star_I)=\prod_{X\in\cal P} f_X(I\cap X),\ \text{where } f_X(Y)=\rho_X^{|Y|}\frac{\eqdet(A_{X\setminus Y})}{\eqdet(A_X)}\,(Y\subseteq X).
\end{equation}
Let $I\subseteq[m]$. By Lemma~\ref{lem:subset} and Proposition~\ref{prop:eqdet}, we have
\begin{equation}\label{eq:eqdet-I}
 \eqdet(A_I)=2^{k_I}\prod_{j=1}^{s}\eqdet(A_{S_j\cap I})\prod_{j=1}^{t}\eqdet(A_{T_j\cap I})=\prod_{X\in \cal P}\eqdet(A_{X\cap I}),
\end{equation}
where $k_I$ is the number of $L_i$ contained in $I$, a set of at most one vector has equideterminant one, and the second equality holds since $A_U$ and the proper subsets of the $A_{L_i}$ are tu-sets. By~\eqref{eq:subsets} and~\eqref{eq:eqdet-I}, the coefficient $\rho_a$ of~\eqref{eq:star} for $M=A$ equals $\rho_X$ for every $a\in X$. Plugging~\eqref{eq:eqdet-I} into~\eqref{eq:star}, with $|\det A|=\prod_{X\in\cal P}\eqdet(A_X)$, gives~\eqref{eq:product}.

Since $f_X(\emptyset)=1$ for every $X$,~\eqref{eq:product} gives $\eqdet(A^\star_Y)=f_X(Y)$ for every $Y\subseteq X$. Moreover, by Proposition~\ref{prop:eqdet} and~\eqref{eq:subsets}, for every nonempty $Y\subseteq X$:
\begin{itemize}
\item if $A_X$ is a tu-set, then $f_X(Y)=1$,
\item if $A_X$ is a te-lace, then $f_X(Y)=2^{|Y|-1}$,
\item if $A_X$ is a thin te-interlace, then $f_X(Y)=1$ if $Y\neq X$, and $f_X(X)=2$,
\item if $A_X$ is a thick te-interlace, then $f_X(Y)=2^{|Y|-1}$ if $Y\neq X$, and $f_X(X)=2^{|X|}$.
\end{itemize}
Recall that a row subset of a te-set is a tu-set if and only if its equideterminant is one, and that two rows of a te-set have the same support if and only if they do not form a tu-set. Hence $A^\star_U$ is a tu-set, and every $A^\star_{S_j}$ is a te-lace (of size two, hence a thin te-interlace, if $|S_j|=2$). Moreover, any two rows of $A^\star_{L_i}$, respectively $A^\star_{T_j}$, form a set of equideterminant two, hence have the same support, so $A^\star_{L_i}$, respectively $A^\star_{T_j}$, is a te-interlace, which is thin, respectively thick, by the value of $f_X(X)$. Finally, for every set $I$ admissible with respect to these te-bricks of $A^\star$, all the factors $f_X(I\cap X)$ equal one, so $A^\star_I$ is a tu-set.
\end{proof}

For a non-spanning te-set $A$ with decomposition~\eqref{eq:decomp}, Lemma~\ref{lem:completion} and Theorem~\ref{thm:dual} show that the decomposition of $\sq A^\star$ is obtained by replacing $A$ by $\sq A$ and $U$ by $U\sqcup K$ in Theorem~\ref{thm:dual}.

For spanning te-interlaces, Theorem~\ref{thm:dual} recovers~\cite[Corollary~3.38]{CGV} up to sign and transposition, with $A^\star=-2A^{-\mathsf T}$ if $A$ is thin, and $A^\star=-4A^{-\mathsf T}$ if $A$ is thick.

\begin{example}\label{ex:cycle}
For odd $n\geq3$, let $C_n$ be the $n\times n$ matrix with rows $e_i+e_{i+1}$ for $i\in[n]$, where $e_{n+1}=e_1$. Then $|\det C_n|=2$, and the proper row subsets of $C_n$ are tu-sets, as incidence matrices of bipartite graphs. Hence $C_n$ is a spanning te-lace, and $C_n^\star$ is a thin te-interlace by Theorem~\ref{thm:dual}.
\end{example}

\section{Polynomial recognition of te-sets}\label{sec:recognition}

In this section, we decide in polynomial time whether a linearly independent set $A$ of $m$ vectors of $\{0,\pm1\}^n$ is a te-set, which suffices by rescaling.
We measure complexity by the number of matrix inversions and total-unimodularity tests, all applied to matrices with at most $n$ rows and $n$ columns, since $m\leq n$. The other operations are polynomial in $n$.
Following Theorem~\ref{thm:decomposition}, we compute a candidate decomposition of $A$ in Section~\ref{sec:candidate}, recognize its bricks in Section~\ref{sec:bricks}, and test their mutual total unimodularity in Section~\ref{sec:mutual}.

\subsection{Candidate decomposition}\label{sec:candidate}

We refer to~\cite{Oxley} for matroid notation and definitions. For a linearly independent set $A$ of $m$ vectors of $\{0,\pm1\}^n$, let $M_2(A)$ be the binary matroid on $[m]$ in which a set $I$ is independent if the rows of $A_I$ are linearly independent over $\F_2$. It has no loops, and two elements are parallel if and only if the corresponding rows have the same support.

\begin{lemma}\label{lem:binary-tu}
Let $A$ be a te-set. A row subset $A_I$ is a tu-set if and only if $I$ is independent in $M_2(A)$.
\end{lemma}

\begin{proof}
If $A_I$ is a tu-set, then it has a maximal minor equal to $\pm1$, so $I$ is independent in $M_2(A)$. Conversely, if $I$ is independent in $M_2(A)$, then $A_I$ has an odd maximal minor. Since $A_I$ is a te-set, $\eqdet(A_I)$ is a power of two by Proposition~\ref{prop:eqdet}, hence equals one, and $A_I$ is a tu-set by Lemma~\ref{lem:eqdet-one}.
\end{proof}

Let $A$ be a te-set with decomposition~\eqref{eq:decomp}. A set $I\subseteq[m]$ which is not admissible contains either some $L_i$ or two elements of some $S_j$ or $T_j$, so $A_I$ is not a tu-set. By Lemma~\ref{lem:binary-tu}, the independent sets of $M_2(A)$ are thus exactly the admissible sets, that is,
\begin{equation}\label{eq:binary-decomp}
 M_2(A)=\mathcal F(U)\oplus
 \bigoplus_{i=1}^{k} \mathcal U_{|L_i|-1,L_i}
 \oplus
 \bigoplus_{j=1}^{s} \mathcal U_{1,S_j}
 \oplus
 \bigoplus_{j=1}^{t} \mathcal U_{1,T_j},
\end{equation}
where $\mathcal F(U)$ is the free matroid on $U$ and $\mathcal U_{r,V}$ is the uniform matroid of rank $r$ on $V$. Since $\mathcal U_{|X|-1,X}$ and $\mathcal U_{1,X}$ are connected for $|X|\geq2$, the connected components of $M_2(A)$ are the coloops, which form $U$, the circuits $L_i$, which have at least three elements, and the parallel classes $S_j$ and $T_j$, which have at least two elements.

Hence, the decomposition of a te-set $A$ can be read from $M_2(A)$, which motivates the following definition. A linearly independent set $A$ of $m$ vectors of $\{0,\pm1\}^n$ has a \emph{candidate decomposition} if every connected component of $M_2(A)$ is a coloop, a circuit with at least three elements, or a parallel class with at least two elements. Its candidate decomposition is then
\begin{equation}\label{eq:candidate}
 A=A_Z\sqcup A_{C_1}\sqcup\cdots\sqcup A_{C_c}
 \sqcup A_{P_1}\sqcup\cdots\sqcup A_{P_p},
\end{equation}
where $Z$ is the set of coloops, the $C_i$ are the circuits, and the $P_j$ are the parallel classes. We call $A_Z$, the $A_{C_i}$, and the $A_{P_j}$ the \emph{candidate bricks} of $A$. As for~\eqref{eq:decomp}, a set $I\subseteq[m]$ is \emph{admissible} if it contains no $C_i$ and at most one element of every $P_j$. Note that $M_2(A)$ does not determine whether a candidate brick $A_{P_j}$ should be a thin or a thick te-interlace.

\begin{proposition}\label{prop:candidate}
Let $A$ be a linearly independent set of $0,\pm1$ vectors.
\begin{enumerate}[label=(\roman*)]
\item One can decide in polynomial time whether $A$ has a candidate decomposition and, if so, compute it.
\item If $A$ is a te-set, then $A$ has a candidate decomposition, whose candidate bricks are the te-bricks of its decomposition.
\end{enumerate}
\end{proposition}

\begin{proof}
(i) The connected components of a binary matroid can be computed in polynomial time, for instance from the fundamental circuits with respect to a basis~\cite{Oxley}. A component $C$ is a circuit if its rank is $|C|-1$, and a parallel class if its rank is one.

(ii) This is the description of the connected components of $M_2(A)$ following~\eqref{eq:binary-decomp}.
\end{proof}

\subsection{Recognizing te-bricks}\label{sec:bricks}

We now show that each type of te-brick can be recognized in polynomial time.
A major tool is the following result of Seymour.

\begin{theorem}[{Seymour~\cite{Seymour}, see also \cite[Chapter~20]{Schrijver}}]\label{thm:seymour}
One can decide in polynomial time whether a rational matrix is totally unimodular.
\end{theorem}

Moreover, equimodularity reduces to total unimodularity by the following result.

\begin{lemma}[\cite{Heller}]\label{lem:eqmod-tu}
Let $M\in\Q^{m\times n}$ have full row rank, and let $D$ be a nonsingular $m\times m$ submatrix of $M$. Then $M$ is equimodular if and only if $D^{-1}M$ is totally unimodular.
\end{lemma}

We now have all the tools needed to recognize each te-brick.

\begin{proposition}\label{prop:bricks}
Let $X$ be a linearly independent set of $m$ vectors of $\{0,\pm1\}^n$.
One can decide whether $X$ is a tu-set, a te-lace, a thin te-interlace, or a thick te-interlace using $O(1)$ matrix inversions and $O(m)$ total-unimodularity tests.
\end{proposition}

\begin{proof}
There are four types of te-bricks.
\begin{itemize}
\item \emph{Tu-sets.} By Theorem~\ref{thm:seymour}, one total-unimodularity test decides whether $X$ is a tu-set.

\item \emph{Te-laces.} By our convention, we have $m\geq3$. Note that $X$ is a te-lace if and only if $X$ is equimodular, $X$ is not a tu-set, and $X\setminus\{x\}$ is a tu-set for every $x\in X$. These conditions are indeed necessary. Conversely, every proper subset of $X$ lies in some $X\setminus\{x\}$, so it is a tu-set, hence equimodular, and $X$ is a te-set, hence a te-lace. By Lemma~\ref{lem:eqmod-tu}, these conditions are checked using one matrix inversion and $m+2$ total-unimodularity tests.

\item \emph{Thin te-interlaces.} If $m=2$, then $X$ is a thin te-interlace if and only if its vectors have the same support. If $m\geq3$, let $\sq X$ be a square completion of $X$, with set of added rows $K$, and let $Y=\sq X^\star$. By Lemma~\ref{lem:completion}, Theorem~\ref{thm:dual}, and Lemma~\ref{lem:involution}, $X$ is a thin te-interlace if and only if $Y$ is a te-set with decomposition $Y_K\sqcup Y_{[m]}$, where $Y_{[m]}$ is a te-lace. In particular, we may assume that $Y$ is a $0,\pm1$ matrix. By Theorem~\ref{thm:decomposition}, this holds if and only if $Y_{[m]}$ is a te-lace and $Y_{[n]\setminus\{a\}}$ is a tu-set for every $a\in[m]$, which is checked by the previous case. In total, we used two matrix inversions and $2m+2$ total-unimodularity tests.

\item \emph{Thick te-interlaces.} By~\eqref{eq:subsets}, $X$ is a thick te-interlace if and only if $X$ is equimodular with $\eqdet(X)=2^m$, and every $Y\subsetneq X$ with $|Y|\geq2$ is equimodular with $\eqdet(Y)=2^{|Y|-1}$. Indeed, these conditions imply that $X$ is a te-set, not a tu-set, in which any two vectors form a te-lace. Since thick te-interlaces have size four or six by the second statement of~\cite[Corollary~1.2]{CV}, we may thus assume that $m\in\{4,6\}$. Then, by Lemma~\ref{lem:eqmod-tu}, these conditions are checked using $O(1)$ matrix inversions and total-unimodularity tests.
\end{itemize}
\end{proof}

\subsection{Mutual total unimodularity}\label{sec:mutual}

Now we have a candidate decomposition composed of te-bricks. It remains to decide whether $A_I$ is a tu-set for every admissible set $I$.
There may be exponentially many admissible sets, as they may contain any element of each parallel class. We will show, using a classical result of Camion, that linearly many choices suffice.

\begin{theorem}[Camion~\cite{Camion}]\label{thm:camion}
Let $M$ and $N$ be two $0,\pm1$ totally unimodular matrices with the same support. Then $N$ is obtained from $M$ by resigning rows and columns.
\end{theorem}

Since the rows of a te-interlace have the same support, Theorem~\ref{thm:camion} allows us to change the chosen row in each te-interlace independently, as follows.

For a $0,\pm1$ matrix $W$ and rows $r_1,\ldots,r_p$, we denote by $W(r_1,\ldots,r_p)$ the matrix obtained by appending these rows to $W$. For $j=1,\ldots,p$, let $\mathcal R_j$ be a nonempty set of $0,\pm1$ rows with a common support. Fix $r_j^0\in\mathcal R_j$ for every $j$, let $W^{(0)}=W(r_1^0,\ldots,r_p^0)$, and, for $r\in\mathcal R_j$, let $W^{(j,r)}$ be obtained from $W^{(0)}$ by replacing $r_j^0$ by $r$.

\begin{lemma}\label{lem:single}
If $W^{(0)}$ and all the matrices $W^{(j,r)}$ for $j=1,\ldots,p$ and $r\in\mathcal R_j$ are totally unimodular, then so are all the matrices $W(r_1,\ldots,r_p)$ for $(r_1,\ldots,r_p)\in\mathcal R_1\times\cdots\times\mathcal R_p$.
\end{lemma}

\begin{proof}
Let $j\in\{1,\ldots,p\}$ and $r\in\mathcal R_j$. By Theorem~\ref{thm:camion}, there exist sign vectors $\varepsilon$ and $\mu$ such that $\diag(\varepsilon)W^{(0)}\diag(\mu)=W^{(j,r)}$. Since these matrices coincide outside the row of $r_j^0$, we have $\varepsilon_a\mu_b=1$ for every nonzero entry $(a,b)$ of $W^{(0)}$ outside this row. Hence, for every matrix $M$ with the same support as $W^{(0)}$ and with $r_j^0$ in the same row, the matrix $\diag(\varepsilon)M\diag(\mu)$ is obtained from $M$ by replacing $r_j^0$ by $r$. Applying successively to $W^{(0)}$ these resignings for $(1,r_1),\ldots,(p,r_p)$ yields $W(r_1,\ldots,r_p)$, which is therefore totally unimodular.
\end{proof}

We are now ready to prove the main result of this section.

\begin{proposition}\label{prop:recognition}
Let $A$ be a linearly independent set of $m$ vectors of $\{0,\pm1\}^n$ with candidate decomposition~\eqref{eq:candidate}. One can decide whether $A$ is a te-set using $O(m^2)$ matrix inversions and total-unimodularity tests.
\end{proposition}

\begin{proof}
By Proposition~\ref{prop:candidate}(ii) and Theorem~\ref{thm:decomposition}, $A$ is a te-set if and only if, in~\eqref{eq:candidate}, every $A_{C_i}$ is a te-lace, every $A_{P_j}$ is a te-interlace, and $A_I$ is a tu-set for every maximal admissible set $I$. There are three cases.
\begin{itemize}
\item \emph{No te-lace.} Suppose that $c=0$. By Proposition~\ref{prop:bricks}, checking whether every $A_{P_j}$ is a te-interlace takes $O(1+\sum_j|P_j|)$ matrix inversions and total-unimodularity tests. If so, the rows of each $A_{P_j}$ have the same support. Choose $r_j^0\in A_{P_j}$ for every $j$. For $I$ maximal admissible, $A_I$ is of the form $A_Z(r_1,\ldots,r_p)$ with $r_j\in A_{P_j}$. By Lemma~\ref{lem:single} with $W=A_Z$ and $\mathcal R_j=A_{P_j}$, all these matrices are tu-sets if and only if $W^{(0)}$ and the $W^{(j,r)}$ with $r\neq r_j^0$ are, which takes $1+\sum_j|P_j|=O(m)$ total-unimodularity tests.

\item \emph{No te-interlace.} Suppose that $p=0$, and let $\sq A$ be a square completion of $A$, with set of added rows $K$. If $A$ is a te-set, then, by Proposition~\ref{prop:candidate}(ii), Lemma~\ref{lem:completion}, and Theorem~\ref{thm:dual}, $\sq A^\star$ is a te-set with decomposition $\sq A^\star_{Z\sqcup K}\sqcup\sq A^\star_{C_1}\sqcup\cdots\sqcup\sq A^\star_{C_c}$, where the $\sq A^\star_{C_i}$ are thin te-interlaces. Conversely, if $\sq A^\star$ is a te-set, then so is $\sq A$ by Theorem~\ref{thm:inverse-transpose} and Lemma~\ref{lem:involution}, hence so is $A$. Thus, by Proposition~\ref{prop:candidate}, we may assume that $\sq A^\star$ is a $0,\pm1$ matrix whose candidate decomposition consists of the coloops $Z\sqcup K$ and the parallel classes $C_1,\ldots,C_c$. The first case applied to $\sq A^\star$ then decides whether $A$ is a te-set using $1+\sum_i|C_i|=O(m)$ matrix inversions and total-unimodularity tests.

\item \emph{No restrictions.} Choose $r_j^0\in A_{P_j}$ for every $j$, and define $W^{(0)}$ and the $W^{(j,r)}$ with $W=A_{Z\sqcup C_1\sqcup\cdots\sqcup C_c}$ and $\mathcal R_j=A_{P_j}$. Their binary matroids are restrictions of $M_2(A)$, so their candidate decompositions consist of their coloops and of $A_{C_1},\ldots,A_{C_c}$. 

We show that $A$ is a te-set if and only if every $A_{P_j}$ is a te-interlace, and $W^{(0)}$ and the $W^{(j,r)}$ with $r\neq r_j^0$ are te-sets. By Proposition~\ref{prop:bricks} and the previous case, this is checked using $O(m)$ matrix inversions and total-unimodularity tests for the $A_{P_j}$ and for each of these at most $m+1$ matrices, hence $O(m^2)$ in total.

The direct implication is obvious. Conversely, the $A_{C_i}$ are te-laces by Proposition~\ref{prop:candidate}(ii), since $W^{(0)}$ is a te-set. Let $I$ be a maximal admissible set, and write $A_I=V(r_1,\ldots,r_p)$, where $r_j$ is the row of $A_I$ in $A_{P_j}$, and $V=A_{I\setminus(P_1\cup\cdots\cup P_p)}$ consists of $A_Z$ and all but one row of each $A_{C_i}$. The matrix $V(r_1^0,\ldots,r_p^0)$, and the matrices obtained from it by replacing one $r_j^0$ by some $r\in A_{P_j}$, are row subsets of the te-sets $W^{(0)}$ and $W^{(j,r)}$ containing no $A_{C_i}$, hence tu-sets. By Lemma~\ref{lem:single} with $W=V$, $A_I$ is a tu-set.
\end{itemize}
\end{proof}

We can now conclude.

\begin{proof}[Proof of Theorem~\ref{thm:main}]
As rescaling preserves total equimodularity and turns totally equimodular matrices into $0,\pm1$ matrices, we rescale the input and reject it if the result is not a $0,\pm1$ matrix. Hence we may assume that the input is a linearly independent set $A$ of $m$ vectors of $\{0,\pm1\}^n$. By Proposition~\ref{prop:candidate}, we may moreover assume that $A$ has a candidate decomposition, which is computed in polynomial time. Proposition~\ref{prop:recognition} then decides whether $A$ is a te-set using $O(m^2)$ matrix inversions and total-unimodularity tests, which are polynomial by Theorem~\ref{thm:seymour}. Finally, every inverted matrix is a $0,\pm1$ matrix, so all the numbers involved have polynomial bit length by Hadamard's inequality.
\end{proof}

\section{Application}\label{sec:applications}

For a matrix $R$, we denote by $\cone(R)$ the cone generated by its rows. The \emph{polar} of a cone $C$ is $C^\star=\{y:y^\top x\leq0\text{ for all }x\in C\}$.

A cone $C\subseteq\R^n$ is \emph{box-integer} if $C\cap\{x:\ell\leq x\leq u\}$ is an integer polyhedron for all $\ell,u\in\Z^n$. Chervet, Grappe, and Robert asked for the complexity of deciding whether a given cone is box-integer~\cite[Open~Problem~2]{CGR}.
They proved that a cone is box-integer if and only if it is box-TDI, which holds if and only if its polar cone $C^\star$ is box-integer~\cite[Lemma~6]{CGR}.
Moreover, a simplicial cone is box-TDI if and only if its primitive generators form a te-set~\cite[Section~4.3.5]{CGV}. Hence, for a rational matrix $R$ of full row rank, both $\cone(R)$ and its polar $\{x:Rx\leq0\}$ are box-integer if and only if $R$ is totally equimodular, and Theorem~\ref{thm:main} gives the following.

\begin{corollary}\label{cor:box-integer}
Let $R$ be a rational matrix of full row rank.
One can decide in polynomial time whether $\cone(R)$, or equivalently $\{x:Rx\leq0\}$, is box-integer.
\end{corollary}

We now turn to the minimal TDI system of a full-dimensional box-integer simplicial cone.
The \emph{Hilbert basis} $\cH(C)$ of a pointed rational cone $C$ is the unique inclusionwise minimal set of integer vectors whose nonnegative integer combinations are exactly the integer points of $C$. If $C$ is full-dimensional and pointed, the unique minimal TDI system with integer left-hand sides describing $C$, called its \emph{Schrijver system}, is $h^\top x\leq0$, $h\in\cH(C^\star)$, see~\cite[Theorems~22.5 and~22.6]{Schrijver}.

The polar of a full-dimensional simplicial cone is generated by its polar matrix. That is, for $R$ invertible,
\begin{equation}\label{eq:polar}
 \cone(R)^\star=\{y:Ry\leq0\}=\cone(R^\star).
\end{equation}
If moreover $\cone(R)$ is box-integer, then $R^\star$ is a te-set.

\begin{corollary}\label{cor:schrijver}
The Schrijver system of a full-dimensional box-integer simplicial cone $C\subseteq\R^n$ has $O(n^2)$ inequalities, which is best possible, and can be computed in polynomial time.
\end{corollary}

\begin{proof}
Let $C=\cone(R)$, where $R\in\Z^{n\times n}$ is invertible with primitive rows (if $C=\{x:Nx\leq0\}$, then $R=N^\star$ by~\eqref{eq:polar}). Since $C$ is box-integer, $R$ is a te-set, and its decomposition~\eqref{eq:decomp} is computed by Proposition~\ref{prop:candidate}, the type of each te-interlace being given by its equideterminant. By~\eqref{eq:polar}, we have $C^\star=\cone(R^\star)$, and, by Theorem~\ref{thm:dual}, the te-bricks of the te-set $R^\star$ are the tu-set $R^\star_U$, the thin te-interlaces $R^\star_{L_i}$, the te-laces $R^\star_{S_j}$, and the thick te-interlaces $R^\star_{T_j}$. Hence, by~\cite[Lemma~4.1 and Theorem~4.2]{CGV}, $\cH(C^\star)$ is the union of the Hilbert bases of the cones generated by these te-bricks, which are explicitly described there. For a te-brick of size $m$, this Hilbert basis has $m$ elements if it is a tu-set, $m+1$ if it is a te-lace, $m+\binom{m}{2}$ if it is a thin te-interlace, and at most $2m+\binom{m}{2}$ if it is a thick te-interlace. Thus $\cH(C^\star)$ has at most
\[
 n+\sum_{i=1}^{k}\binom{|L_i|}{2}+s+\sum_{j=1}^{t}\Bigl(\binom{|T_j|}{2}+|T_j|\Bigr)=O(n^2)
\]
elements. For the te-lace $C_n$ of Example~\ref{ex:cycle}, $\cH(\cone(C_n)^\star)$ has $n+\binom{n}{2}$ elements.
\end{proof}

\section*{Acknowledgements}

During the preparation of this work, the authors used Claude (Anthropic), through the Claude Code interface, to restructure and edit the manuscript, to draft and shorten proofs, to check notation and cross-references, and to compare citations with the cited works.
Theorem~\ref{thm:inverse-transpose} is the one of the authors.
We are grateful to Patrick Chervet who gave the idea to use Camion's signing algorithm. This was fruitful as a later interaction between the second author and Claude Opus 5.4 led to Proposition~\ref{prop:recognition}.
The authors verified all mathematical arguments and references, and take full responsibility for the content of this article.

\paragraph{Statements and Declarations} Competing interests: none. Data availability: not applicable, as no datasets were generated or analysed.

\end{document}